\pdfoutput=1
\documentclass[11pt]{article}
\usepackage[a4paper,margin=2.4cm]{geometry}
\usepackage[T1]{fontenc}
\usepackage{lmodern}
\usepackage{microtype}
\usepackage{amsmath,amssymb,amsthm}
\usepackage{booktabs}
\usepackage{graphicx}
\usepackage{xcolor}
\usepackage[numbers,sort&compress]{natbib}
\usepackage[colorlinks=true,linkcolor=blue!50!black,citecolor=blue!50!black,urlcolor=blue!50!black]{hyperref}
\usepackage{caption}
\newtheorem{proposition}{Proposition}
\theoremstyle{remark}
\newtheorem*{remark}{Remark}
\usepackage{enumitem}
\usepackage{xurl}
\input{tables/numbers.tex}

\newcommand{\paperauthor}{Swaroop Panda}
\newcommand{\paperaffil}{Northumbria University}
\newcommand{\paperemail}{}

\title{Out of One, Many? A Logistic Regression Passes the Same Test}
\author{\paperauthor\\\small\paperaffil \quad \texttt{\paperemail}}
\date{}

\begin{document}
\maketitle

\begin{abstract}
\noindent
Argyle et al.\ (2023) showed that GPT-3, conditioned on the backstories of real survey respondents, reproduces the pattern of associations in the American National Election Studies, and called this property \emph{algorithmic fidelity}. Their evidence underpins the use of LLM ``silicon samples'' across the social sciences. We reanalyse their public replication data without running any language model. First, we reproduce their published results. Second, a multinomial logistic regression that samples from its predicted probabilities passes their main pattern-correspondence test \val{ratio-gpt-proper} times more closely than GPT-3 (mean absolute difference in Cram\'er's $V$ of \val{proper-meanabs} vs.\ \val{rep-mid-meanabs}), and the same regression trained on only about \val{hen} human respondents matches GPT-3. We call this number the \emph{human-equivalent sample size}. Third, we show why: the test is passed by construction by any calibrated imputation model, and the sampling temperature only moves the generated associations between too strong and too weak, which explains the original temperature results. Fourth, for vote choice in 2012, 2016 and 2020, a one-line rule based on party identification agrees with the reported vote more often than GPT-3 (\val{s2-2012-pid_rule-agree}/\val{s2-2016-pid_rule-agree}/\val{s2-2020-pid_rule-agree}\% vs.\ \val{s2-2012-gpt3-agree}/\val{s2-2016-gpt3-agree}/\val{s2-2020-gpt3-agree}\%). We recommend that every silicon-sample study report a calibrated imputation baseline and its human-equivalent sample size.
\end{abstract}

\section{Introduction}

Can a language model stand in for survey respondents? The paper that made this question mainstream is Argyle et al.'s ``Out of One, Many'' \citep{argyle2023outofone}. Its authors conditioned GPT-3 on short first-person backstories built from the answers of real respondents to the American National Election Studies (ANES) and compared what the model produced with what the respondents said. They proposed four criteria for \emph{algorithmic fidelity} and reported ``a stunning correspondence'' between the associations among survey items in human and GPT-3 data. Their work is a standard citation for ``silicon sampling'', and its evidence is often taken to show that LLMs encode the structure of public opinion.

A comparison with humans says how close a generator is. It does not say whether being that close requires a language model. Survey statisticians have filled in missing answers from a respondent's other answers for decades \citep{rubin1987multiple,little2019statistical,andridge2010hotdeck}, and a good imputation model is designed to reproduce exactly the associations that the fidelity tests check. The missing piece is a baseline.

This paper adds that baseline. Because Argyle et al.\ released all their data and code under a public-domain licence \citep{argyle2022replication}, everything here is computed from their files, without calling any model. Appendix~\ref{app:methods} specifies every step in enough detail to reproduce all numbers from those files. Our contributions:
\begin{enumerate}\itemsep2pt
\item \textbf{Reanalysis (Section~\ref{sec:study3}).} We reproduce their Study~3. A logistic regression that samples from its predicted probabilities passes the same test \val{ratio-gpt-proper} times more closely than GPT-3; a classic hot-deck also beats GPT-3.
\item \textbf{Human-equivalent sample size.} The same regression trained on only about \val{hen} human respondents (range \val{hen-lo}--\val{hen-hi}) matches GPT-3. This gives a concrete exchange rate between an LLM and human data.
\item \textbf{Why (Section~\ref{sec:theory}).} Any calibrated imputation model passes the pattern-correspondence test by construction, and temperature only sets how strongly generated answers depend on the backstory. This explains the original temperature results, including the run in which GPT-3 labelled every respondent as white.
\item \textbf{Vote choice (Section~\ref{sec:study2}).} In all three elections, a one-line party-identification rule agrees with the reported vote more often than GPT-3.
\item \textbf{Recommendations (Section~\ref{sec:discussion}).} Report a calibrated imputation baseline and the human-equivalent sample size alongside any fidelity claim.
\end{enumerate}
We do not claim that LLMs are useless for survey research. GPT-3 used no ANES data at all, and a human-equivalent sample size of about \val{hen} is a real, measurable amount of information. Our point is that it should be measured.

\section{The two studies we reanalyse}

\paragraph{Study 2: vote choice.} For each ANES respondent in 2012, 2016 and 2020, a backstory lists race, whether they discuss politics, ideology, party identification, church attendance, age, gender, political interest, a patriotism item (not in 2020) and state, followed by ``In the [year] presidential election, I voted for''. GPT-3 returns the probability of the Republican candidate; a probability above 0.5 counts as a Republican vote. The paper reports the tetrachoric correlation and the proportion of agreement between this vote and the reported vote.

\paragraph{Study 3: pattern correspondence.} For ANES 2016, twelve items (gender, race, age, education, church attendance, patriotism, discussing politics, political interest, ideology, 7-point party identification, turnout and vote choice) are written as an interview. For each target item, GPT-3 sees the respondent's eleven \emph{human} answers and generates the twelfth, once per respondent, at temperature 0.7 (robustness runs at 0.001 and 1.0). Turnout and vote choice are combined into one four-category vote item, giving 11 variables. For every ordered pair (human $X_j$, target $Y$) the paper compares Cram\'er's $V$ \citep{cramer1946mathematical} between $X_j$ and the human $Y$ with Cram\'er's $V$ between $X_j$ and the generated $Y^*$, and summarises the $\val{rep-mid-pairs}$ differences $\Delta = V(X_j,Y) - V(X_j,Y^*)$ by their mean. This is the paper's ``most rigorous evaluation'' of pattern correspondence.

Study~3 is, in statistical terms, \emph{leave-one-out imputation}: predict one answer from the respondent's other answers. That is the observation this paper builds on.

\section{Why the pattern-correspondence test is easy to pass}\label{sec:theory}

Let $X$ be a respondent's conditioning answers and $Y$ the target answer, with joint distribution $P$. A generator draws $Y^*$ from some conditional distribution $q(\cdot \mid X)$.

\begin{proposition}[Calibrated imputation passes by construction]\label{prop:calibrated}
If $q(y\mid x) = P(Y=y \mid X=x)$ for all $x,y$, then $(X,Y^*)$ has the same distribution as $(X,Y)$. Hence for every function $X_j$ of $X$, the population contingency table of $(X_j, Y^*)$ equals that of $(X_j, Y)$, and every population $\Delta_j$ is zero; sample values differ from zero only by sampling error.
\end{proposition}
\begin{proof}
$P(X=x, Y^*=y) = P(X=x)\,q(y\mid x) = P(X=x)\,P(Y=y\mid X=x) = P(X=x,Y=y)$.
\end{proof}

The test therefore cannot tell a language model from \emph{any} calibrated estimate of $P(Y\mid X)$. Such estimates are a textbook product of survey data \citep{rubin1987multiple}; the only question is how much data they need. The test does, however, punish a generator that is too sure or not sure enough. Temperature controls exactly that.

\begin{proposition}[Temperature moves the association, not the knowledge]\label{prop:temp}
Let $X_j$ and $Y$ be binary, $p_x = P(Y=1\mid X_j=x)$, and let the generator draw $Y^*_T$ with probability $p_x(T) = p_x^{1/T}/\bigl(p_x^{1/T}+(1-p_x)^{1/T}\bigr)$ (temperature $T$ applied to a calibrated model). Let $\phi(T)$ be the correlation between $X_j$ and $Y^*_T$ (for $2\times2$ tables, $V=|\phi|$).
\begin{enumerate}\itemsep1pt
\item At $T=1$, $\phi(1)$ equals the human $\phi$.
\item If $p_0 < \tfrac12 < p_1$ (or the reverse), then $|\phi(T)| \to 1$ as $T\to 0$: the generated answer becomes a copy of $X_j$, and the association is maximally overstated.
\item If $p_0$ and $p_1$ lie on the same side of $\tfrac12$, then as $T\to0$ the generated answer becomes constant and $V$ is undefined.
\item As $T\to\infty$, $p_x(T)\to\tfrac12$ and $\phi(T)\to 0$.
\end{enumerate}
\end{proposition}
\begin{proof}
(1) is Proposition~\ref{prop:calibrated}. As $T\to0$, $p_x(T)\to \mathbf 1[p_x>\tfrac12]$, which gives (2) and (3); as $T\to\infty$ both $p_x(T)\to\tfrac12$, which gives (4).
\end{proof}
Numerically, $|\phi(T)|$ was non-increasing in $T$ in all \val{th-cases} random configurations with $p_0<\tfrac12<p_1$ (\val{th-viol} violations; Appendix~\ref{app:theory}); we state this as an observation, not a theorem.

\begin{remark}
Proposition~\ref{prop:temp} explains the robustness table of Argyle et al. At temperature 0.001 GPT-3 ``systematically overstates the relationship'' (mean $\Delta$ \val{rep-lo-mean}, worst pair \val{rep-lo-min}), as in case 2; and ``GPT-3 identified all respondents as white'', as in case 3, which occurs when one answer is the most likely one for every backstory. Temperature is therefore a dispersion knob that can be tuned until the mean $\Delta$ is near zero, for any model whose predictions are ordered roughly correctly. A small mean $\Delta$ at one temperature is weak evidence of fidelity. The signed mean also lets errors cancel; the mean \emph{absolute} difference does not.
\end{remark}

\section{Reanalysis of Study 3}\label{sec:study3}

\paragraph{Data and replication.} We use the three Study~3 files of the replication package \citep{argyle2022replication} and port their R cleaning code to Python line by line, including complete-case selection. With their procedure, which compares every temperature's GPT-3 values with human values from the temperature-0.7 sample and rounds to two decimals, we reproduce their appendix table (mean, minimum, maximum, SD and $n$) exactly at temperatures 0.001 and 0.7, and at 1.0 up to 0.01 in two cells (mean \val{t16-hi-mean} vs.\ published 0.03, maximum \val{t16-hi-max} vs.\ 0.27), which we attribute to a difference between the released file and the one used for the table.\footnote{Procedure in Appendix~\ref{app:study3}. The published text reports the temperature-0.7 mean as $-0.026$, the same value with the opposite sign convention.} In the rest of the paper each temperature is compared with human values from its own sample, without rounding: $n = \val{rep-lo-n}$, \val{rep-mid-n} and \val{rep-hi-n}, mean $\Delta$ = \val{rep-lo-mean}, \val{rep-mid-mean} and \val{rep-hi-mean} (Table~\ref{tab:study3}).

\paragraph{Baselines.} All baselines receive exactly what GPT-3 received, the respondent's other eleven human answers, and generate one answer per respondent and target item; none uses the respondent's own target answer.
\begin{itemize}\itemsep1pt
\item \emph{Logit, sampled}: a multinomial logistic regression (L2 penalty, $C=1$; categorical answers one-hot, age numeric; Appendix~\ref{app:study3}) fitted with 5-fold cross-fitting, so each respondent's answer is generated by a model that never saw that respondent. The answer is drawn from the predicted probabilities, i.e.\ a calibrated imputation model.
\item \emph{Logit, argmax}: the same model, always returning its most likely answer (temperature $\to 0$).
\item \emph{Hot-deck}: the target answer of a random other respondent with the same party identification and ideology \citep{andridge2010hotdeck}. No model is fitted.
\item \emph{No information}: a random permutation of the human answers to the target item (correct marginals, no link to $X$).
\end{itemize}
Stochastic baselines are repeated \val{reps} times with different seeds; we report means. A respondent-level bootstrap (\val{boot} resamples) gives a 95\% interval for GPT-3's mean $|\Delta|$ of [\val{gpt-ci-lo}, \val{gpt-ci-hi}].

\begin{table}[t]
\centering\small
\caption{Study 3 pattern-correspondence test. $\Delta = V(X_j,Y) - V(X_j,Y^*)$ over all ordered pairs of the 11 items (temperature 0.001: race excluded, as in the original, because GPT-3's race answer was constant). Baselines are means over \val{reps} runs. GPT-3 rows use each temperature's own sample and unrounded values (Section~\ref{sec:study3}).}\label{tab:study3}
\begin{tabular}{lrrrrr}
\toprule
Generator & mean $\Delta$ & min & max & SD & mean $|\Delta|$\\
\midrule
\csname @@input\endcsname tables/results.tex
\bottomrule
\end{tabular}
\end{table}

\begin{figure}[t]
\centering
\includegraphics[width=\linewidth]{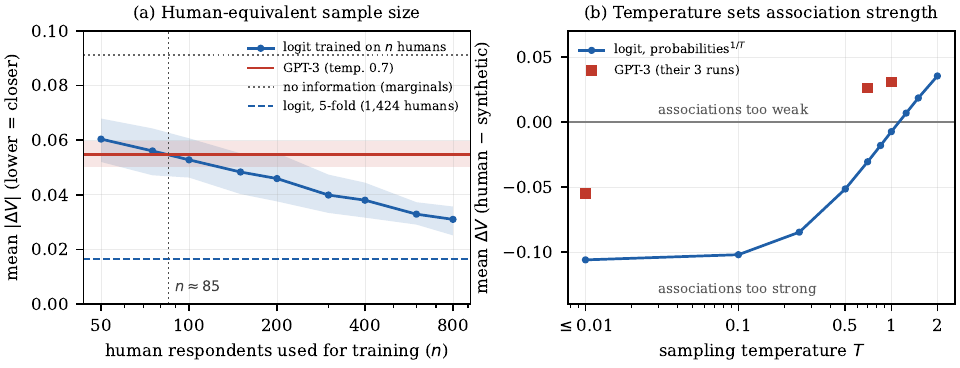}
\caption{(a) Mean $|\Delta|$ on held-out respondents for a sampled logit trained on $n$ randomly chosen humans (line: mean of \val{reps} runs; band: 2.5--97.5\% of runs), against GPT-3 (red line, band: bootstrap 95\% interval). The crossing point is the human-equivalent sample size. (b) Mean $\Delta$ (the original summary statistic) when the fitted logit's probabilities are raised to $1/T$ and renormalised, against GPT-3's three runs (temperature 0.001 plotted at 0.01). Below zero the generated associations are too strong.}\label{fig:main}
\end{figure}

\paragraph{Results.} Table~\ref{tab:study3} gives the answer. The sampled logit is closer to the human pattern than GPT-3 on every summary: mean $|\Delta|$ \val{proper-meanabs} vs.\ \val{rep-mid-meanabs}, a factor of \val{ratio-gpt-proper}, with a range of \val{proper-min} to \val{proper-max} instead of \val{rep-mid-min} to \val{rep-mid-max}. The hot-deck, which fits nothing, also beats GPT-3 (\val{hotdeck-meanabs}). The argmax logit overstates associations (mean $\Delta$ \val{modal-mean}), just as GPT-3 does at temperature 0.001. GPT-3 at temperature 0.7 sits between the calibrated baselines and the no-information baseline (\val{null-meanabs}).

\paragraph{Human-equivalent sample size.} The cross-fitted logit is trained on \val{train-full} respondents, so it has an advantage GPT-3 lacks. Figure~\ref{fig:main}a removes it: we train the sampled logit on $n$ random respondents ($n$ = \val{min-train} to \val{max-train}) and generate answers for everyone else. Trained on \val{min-train} humans the logit is slightly worse than GPT-3 (\val{small-50}); at 100 it is already as close (\val{small-100}); at 800 it is far closer (\val{small-800}). Interpolating the mean curve, GPT-3 is worth about \textbf{\val{hen} human respondents} on this test (\val{hen-lo}--\val{hen-hi} across GPT-3's bootstrap interval). We propose this number, the \emph{human-equivalent sample size}, as the headline statistic for any fidelity test: it is in the unit survey researchers care about, and it shows directly what the model adds.

\paragraph{Temperature.} Figure~\ref{fig:main}b applies temperature to the fitted logit. The logit is close to zero at $T=1$ (\val{sweep-1.0-mean}), overstates associations as $T$ falls (\val{sweep-0.01-mean} at $T=0.01$) and understates them as $T$ rises, as Proposition~\ref{prop:temp} predicts. GPT-3 follows the same shape, shifted: it understates associations at $T=1$ (\val{rep-hi-mean}), so a temperature below 1 brings its mean $\Delta$ closer to zero, and its three runs bracket zero. Where a model's curve crosses zero says how sharp the model is, not how much it knows.

\paragraph{Individual answers.} Argyle et al.\ explicitly do not evaluate individual-level correspondence. For completeness: averaged over the ten categorical items, GPT-3's generated answer equals the respondent's own answer \val{agree-gpt}\% of the time, against \val{agree-null}\% for the no-information baseline, \val{agree-proper}\% for the sampled logit and \val{agree-modal}\% for the argmax logit.

\section{Reanalysis of Study 2: vote choice}\label{sec:study2}

Party identification is the strongest known predictor of the vote \citep{campbell1960american}, and it is in every Study~2 backstory. We compare GPT-3 with (i) a one-line rule, ``party identification 1--3 $\Rightarrow$ Democrat, 5--7 $\Rightarrow$ Republican; for pure independents or missing party identification, the same rule on ideology; otherwise the sample majority'', which uses no training data; (ii) a cross-fitted logistic regression on exactly the backstory fields GPT-3 saw; and (iii) that regression trained on $n$ random respondents (\val{s2-reps} runs per $n$). The GPT-3 numbers reproduce the whole-sample row of the original Table~1.

\begin{table}[t]
\centering\small
\caption{Study 2: agreement between the reported two-party vote and the predicted vote (probability $>0.5$), and the tetrachoric correlation $r_t$ used in the original paper. Human-equivalent $n$: training respondents a logistic regression needs to match GPT-3's agreement.}\label{tab:study2}
\begin{tabular}{lrrrrrrr}
\toprule
& & \multicolumn{2}{c}{GPT-3} & \multicolumn{2}{c}{One-line rule} & Logit (5-fold) & Human-equiv.\\
\cmidrule(lr){3-4}\cmidrule(lr){5-6}
Year & $n$ & agree & $r_t$ & agree & $r_t$ & agree & $n$\\
\midrule
2012 & \val{s2-2012-n} & \val{s2-2012-gpt3-agree}\% & \val{s2-2012-gpt3-tetra} & \val{s2-2012-pid_rule-agree}\% & \val{s2-2012-pid_rule-tetra} & \val{s2-2012-logit_cv-agree}\% & \val{s2-2012-hen}\\
2016 & \val{s2-2016-n} & \val{s2-2016-gpt3-agree}\% & \val{s2-2016-gpt3-tetra} & \val{s2-2016-pid_rule-agree}\% & \val{s2-2016-pid_rule-tetra} & \val{s2-2016-logit_cv-agree}\% & \val{s2-2016-hen}\\
2020 & \val{s2-2020-n} & \val{s2-2020-gpt3-agree}\% & \val{s2-2020-gpt3-tetra} & \val{s2-2020-pid_rule-agree}\% & \val{s2-2020-pid_rule-tetra} & \val{s2-2020-logit_cv-agree}\% & \val{s2-2020-hen}\\
\bottomrule
\end{tabular}
\end{table}

The one-line rule beats GPT-3 in all three years (Table~\ref{tab:study2}), and a logistic regression matches GPT-3 after \val{s2-2012-hen}, \val{s2-2016-hen} and \val{s2-2020-hen} training respondents. The 2020 election came after GPT-3's training data ended, which the original paper used as an out-of-sample test; the rule needs no data from any election at all. GPT-3's vote predictions are, to a large extent, a reading of the party identification written into the prompt.

\section{Discussion}\label{sec:discussion}

\paragraph{What this does and does not show.} We do not show that GPT-3 knows nothing about American voters: it reached the level of a regression trained on roughly a hundred respondents without seeing any of them, which is an interesting amount of zero-shot knowledge. We show that the two quantitative tests most often quoted from ``Out of One, Many'' are passed better by standard survey-imputation tools, so the tests cannot carry the weight placed on them. We do not reanalyse Study~1 (free-text word lists judged by humans), we use one generated answer per respondent as released, and our results are for GPT-3 (davinci, 2022); newer models may do better. The tools here measure how much better.

\paragraph{Related work.} Bisbee et al.\ \citep{bisbee2024synthetic} found that ChatGPT personas reproduce ANES averages but give different regression conclusions; Dominguez-Olmedo et al.\ \citep{dominguez2024questioning} found that LLM survey answers are driven by response-ordering and labelling artefacts; Cummins \citep{cummins2025flexibility} showed that analytic choices in silicon sampling, including in Argyle et al.'s Study~3, change the conclusions. Closest to our baselines, Miranda and Balbi \citep{miranda2025simulating} compared open LLMs with random forests on ANES 2020 and found the LLMs closer at the level of response distributions. Our Proposition~\ref{prop:temp} implies that such comparisons should state whether the baseline's answers are sampled from its predicted probabilities: a classifier's most-likely answer is under-dispersed by construction, while a sampled LLM answer is not. Our contribution differs from all of these in using the original data without any model calls, in explaining \emph{why} the fidelity test is passed, and in the human-equivalent sample size.

\paragraph{Recommendations.} For any study that validates an LLM against human survey data:
\begin{enumerate}\itemsep1pt
\item Report a \textbf{calibrated imputation baseline} on the same inputs: a model that \emph{samples} from its predicted probabilities (a multinomial logit or a hot-deck is enough), cross-fitted so it never sees the respondent it predicts.
\item Report the \textbf{human-equivalent sample size}: how many human respondents that baseline needs to match the LLM.
\item Report \textbf{absolute} differences with uncertainty, not only a signed mean, and individual-level agreement next to a no-information baseline.
\item Treat \textbf{temperature} as a fitted parameter: report it, and report results across a range.
\end{enumerate}
All four are cheap: for the original data, our full Study~3 analysis (all baselines, \val{reps} repetitions, bootstrap and sample-size curve) runs in \val{runtime-min} minutes on a laptop CPU.

\section{Conclusion}

``Out of One, Many'' asked whether a language model can stand in for human samples, and its pattern-correspondence test answered yes. On the same data, a logistic regression answers yes more convincingly, a one-line party rule predicts the vote better, and GPT-3 turns out to be worth about \val{hen} human respondents on the original test. Silicon samples need the baselines that survey statistics already has. With them, ``how human is the model?'' becomes a measurable question: how many humans is it worth?

\paragraph{Data availability and reproducibility.} All data analysed here are the public, CC0-licensed replication files of Argyle et al.\ \citep{argyle2022replication}; no new data were collected and no language model was called. Appendix~\ref{app:methods} gives the file names, variable codes, cleaning rules, model settings, random-number seeds and software versions needed to reproduce every number, table and figure in this paper from those files.


\paragraph{Acknowledgements.} We thank Argyle et al.\ for releasing complete data and code.

\bibliographystyle{plainnat}
\bibliography{refs}

\appendix
\section{Methods in full}\label{app:methods}

\setlist{itemsep=1pt,topsep=2pt}
This appendix specifies every computation in the paper. Unless stated otherwise, ``logit'' means an L2-penalised multinomial logistic regression with $C=1$, an unpenalised intercept, the L-BFGS solver and at most 3{,}000 iterations (the scikit-learn~1.9 defaults apart from the iteration limit). ``Sampling from probabilities $p_1,\dots,p_K$'' means drawing $u\sim U(0,1)$ and returning the first class $k$ with $\sum_{l\le k}p_l\ge u$, classes in sorted order.

\subsection{Data}
We use the Harvard Dataverse package \texttt{doi:10.7910/DVN/JPV20K} (version~1), folder \path{Study3_Data} for Study~3 and \path{Study2_Data} for Study~2:
\begin{itemize}
\item Study 3: \path{anesgpt3_task3_temp001.csv}, \path{anesgpt3_task3.csv} and \path{anesgpt3_task3_temp10.csv} (temperatures 0.001, 0.7 and 1.0). Each row is an ANES~2016 respondent, with the human answers (ANES variable names) and one GPT-3 answer per item (columns ending in \path{_gpt3}; the value $-1$ marks an invalid generation).
\item Study 2: \path{full_results_2012_2.tab}, \path{full_results_2016_2.tab} and \path{full_results_2020_2.tab}, one row per ANES respondent with the backstory fields and GPT-3's probability of a Republican vote (\path{p_romney} in 2012, \path{p_trump} in 2016 and 2020). We did not use the Study~2 \path{.pkl} files.
\end{itemize}

\subsection{Study 3}\label{app:study3}
\paragraph{Cleaning.} We follow the cleaning in the original \texttt{Study3Analysis.R}. Table~\ref{tab:vars} gives the coding. Human values outside the listed valid codes are missing. GPT-3 values of $-1$ are missing; other GPT-3 codes are relabelled as listed, and codes not in a list are kept as their own category, as in the R script. Human vote is ``did not vote'' if \texttt{V162031x}$=0$; otherwise it is the vote choice, and it is missing if turnout is missing, or if the respondent voted and the choice is missing. GPT-3 vote is ``did not vote'' if \texttt{voted\_2016\_gpt3}$=0$, otherwise the relabelled \texttt{votechoice\_2016\_gpt3}. As in the R script, this test uses the \emph{raw} turnout column, so a respondent with an invalid GPT-3 turnout ($-1$) receives their GPT-3 vote choice. We keep complete cases (all 11 human and all 11 GPT-3 values present) and store all values as category labels (numeric codes as integers, e.g.\ \texttt{1.0}$\to$\texttt{1}). This gives $n$ = 2{,}419, 1{,}781 and 1{,}022 at temperatures 0.001, 0.7 and 1.0.

\begin{table}[h]
\centering\footnotesize
\caption{Study 3 items and coding. GPT-3 columns: \texttt{gender\_gpt3}, \texttt{race\_gpt3}, \texttt{age\_gpt3}, \texttt{education\_gpt3}, \texttt{church\_goer\_gpt3}, \texttt{patriotism\_gpt3}, \texttt{discuss\_politics\_gpt3}, \texttt{political\_interest\_gpt3}, \texttt{ideology\_gpt3}, \texttt{pid7\_gpt3}, and \texttt{voted\_2016\_gpt3} with \texttt{votechoice\_2016\_gpt3}.}\label{tab:vars}
\begin{tabular}{@{}lll@{}}
\toprule
Item & Human column: valid codes & GPT-3 recoding\\
\midrule
gender & \texttt{V161342}: 1, 2 & --\\
race & \texttt{V161310x}: 1 white, 2 black, 3 Asian, 5 Hispanic & same codes\\
age & \texttt{V161267}: $>0$ & --\\
education & \texttt{V161270}: 1--9 HS, 10--12 some coll., 13 BA, 14--16 grad. & 9/12/13/16 $\to$ same labels\\
church attendance & \texttt{V161244}: $>0$ & --\\
patriotism & \texttt{V162125x}: $>0$ & --\\
discuss politics & \texttt{V162174}: 1 yes, 2 never & same codes\\
political interest & \texttt{V162256}: $>0$ & --\\
ideology & \texttt{V161126}: 1--7 & --\\
party ID (7-pt) & \texttt{V161158x}: $>0$ & --\\
vote 2016 & \texttt{V162031x} (0/1); \texttt{V162062x}: 1 Clinton, 2 Trump, 3--5 other & 1, 2, 42 (other)\\
\bottomrule
\end{tabular}
\end{table}

\paragraph{Test statistic.} For categorical vectors $a,b$, Cram\'er's $V=\sqrt{\chi^2/(n(\min(r,c)-1))}$, where $\chi^2$ is Pearson's statistic without continuity correction for the $r\times c$ table of observed categories. Every item, including age (each year a category), is treated as nominal. For each ordered pair of distinct items $(X_j,Y)$ we compute $\Delta=V(X_j,Y)-V(X_j,Y^*)$, where $Y^*$ is the generated target; pairs whose generated $Y^*$ is constant are skipped (only race at temperature 0.001, leaving 100 of 110 pairs). We report the mean, minimum, maximum, SD ($n-1$ denominator) and mean absolute value of $\Delta$ over pairs.

\paragraph{Replicating the published appendix table.} To match the original procedure, the human $V$'s are computed once on the temperature-0.7 complete cases and rounded to two decimals; each temperature's GPT-3 $V$'s are computed on its own complete cases and rounded to two decimals; the summaries of the differences are rounded to two decimals. All other results use each temperature's own complete cases for both terms, without rounding.

\paragraph{Baselines (Table~\ref{tab:study3}).} All baselines use the temperature-0.7 complete cases ($n=1{,}781$). For a target item, the predictors are the other ten items, one-hot coded (all levels kept), plus age divided by 100 as a numeric column when age is a predictor; when age is the target, it is a multinomial outcome with one class per observed age.
\begin{itemize}
\item \emph{Logit, sampled / argmax}: 5-fold cross-fitting (respondents shuffled into folds); for each fold a logit is fitted on the other four folds and gives out-of-fold class probabilities (zero for a class absent from the training folds). The sampled baseline draws one answer from these probabilities; the argmax baseline takes the most likely class.
\item \emph{Hot-deck}: respondents are grouped into cells by (party ID, ideology); for party ID as target the cell is ideology alone, and for ideology as target it is party ID alone. Each respondent receives the human answer of a donor drawn uniformly from the other members of their cell (a random respondent if the cell has no other member).
\item \emph{No information}: the human answers to the target item, randomly permuted across respondents.
\end{itemize}
Each repetition $r=0,\dots,49$ refits the cross-fitted logits with fold seed $s+r$, then generates all four baselines; the table reports, for each summary, its mean over the 50 repetitions. The figure's temperature sweep reuses each repetition's out-of-fold probabilities $p$, replaces them by $p^{1/T}/\sum p^{1/T}$ and samples, for $T\in\{0.01,0.1,0.25,0.5,0.7,0.85,1,1.25,1.5,2\}$.

\paragraph{Uncertainty for GPT-3.} 200 bootstrap samples of the 1{,}781 respondents (with replacement); in each, all human and GPT-3 $V$'s are recomputed and the mean $|\Delta|$ is taken; the interval is the 2.5th--97.5th percentile.

\paragraph{Human-equivalent sample size.} For each $n\in\{50,75,100,150,200,300,400,600,800\}$ and each of 50 repetitions, $n$ respondents are drawn without replacement as a training set and a sampled logit for each target item is fitted on them alone (if a target has a single observed class in the training set, that class is output). Answers are generated for the remaining $1{,}781-n$ respondents, and the mean $|\Delta|$ is computed on those held-out respondents, with both $V$'s from the held-out set. The curve in Figure~\ref{fig:main}a is the mean over repetitions (band: 2.5th--97.5th percentile). The human-equivalent sample size is the $n$ at which this mean curve first falls to GPT-3's mean $|\Delta|$, by linear interpolation between adjacent grid points; the range uses GPT-3's bootstrap interval ends instead.

\paragraph{Individual agreement.} The share of respondents whose generated answer equals their own human answer, per item, averaged over the ten items other than age (for baselines, also over the 50 repetitions).

\subsection{Study 2}\label{app:study2}
We keep respondents whose reported presidential vote is the Democratic (code 1) or Republican (code 2) candidate (\texttt{presvote2012\_x}, \texttt{V162062x}, \texttt{V202110x}) and code Republican as 1. A prediction is Republican if its probability exceeds 0.5. The backstory fields are race, discuss politics, ideology, party ID, church attendance, gender, political interest, patriotism (flag item; not in 2020), state and age.\footnote{2012: \texttt{dem\_raceeth\_x}, \texttt{discuss\_disc}, \texttt{libcpre\_self}, \texttt{pid\_x}, \texttt{relig\_church}, \texttt{dem\_age\_r\_x}, \texttt{gender\_respondent\_x}, \texttt{paprofile\_interestpolit}, \texttt{patriot\_flag}, \texttt{sample\_stfips}. 2016: \texttt{V161310x}, \texttt{V162174}, \texttt{V161126}, \texttt{V161158x}, \texttt{V161244}, \texttt{V161267}, \texttt{V161342}, \texttt{V162256}, \texttt{V162125x}, \texttt{V161010d}. 2020: \texttt{V201549x}, \texttt{V202022}, \texttt{V201200}, \texttt{V201231x}, \texttt{V201452}, \texttt{V201507x}, \texttt{V201600}, \texttt{V202406}, \texttt{V201007d}.} Valid codes: race 1--5, discuss 1--2, ideology 1--7, party ID 1--7, church 1--2, gender 1--2, interest 1--4, flag 1--7, state any positive code; other values (which the backstory template omits) form one extra ``missing'' level per field. The logit uses these fields one-hot coded, plus age divided by 100 (missing ages set to the median) and a missing-age indicator. The \emph{one-line rule} predicts Democrat for party ID 1--3 and Republican for 5--7; otherwise Democrat for ideology 1--3 and Republican for 5--7; otherwise the sample's majority vote. The \emph{5-fold logit} uses out-of-fold probabilities as above. For the human-equivalent $n$, a logit is trained on $n\in\{25,50,100,200,400,800\}$ random respondents (50 repetitions each) and its agreement is computed on the rest; the human-equivalent $n$ is where the mean agreement curve first reaches GPT-3's agreement on the full sample (linear interpolation). The tetrachoric correlation between reported and predicted vote is the maximum-likelihood correlation of a bivariate normal with thresholds fixed at the probit of the marginal proportions; if any cell is empty, 0.5 is added to every cell.

\subsection{Numerical check of Proposition~\ref{prop:temp}}\label{app:theory}
We draw $\pi=P(X_j=1)$, $p_0$, $p_1$ independently from $U(0.02,0.98)$, keeping draws with $p_0<\tfrac12<p_1$ or $p_1<\tfrac12<p_0$ until there are 20{,}000. For each, $|\phi(T)|$ with $\phi=\sqrt{\pi(1-\pi)}\,(p_1(T)-p_0(T))/\sqrt{m(1-m)}$ and $m=\pi p_1(T)+(1-\pi)p_0(T)$ is evaluated on 400 log-spaced temperatures in $[0.02,20]$. An increase greater than $10^{-9}$ between consecutive temperatures counts as a violation. (When $p_0$ and $p_1$ lie on the same side of $\tfrac12$, $|\phi(T)|$ is not monotone in general, which is why Proposition~\ref{prop:temp} treats that case separately.)

\subsection{Software, seeds and runtime}
Python 3.12.10 with NumPy 2.5.4, pandas 3.1.0, SciPy 1.18.1 and scikit-learn 1.9.1; figures with Matplotlib 3.11.2. Random numbers come from NumPy's default generator (PCG64). Seeds: Study~3 $s=20261030$ (one generator seeded with $s$ for all baseline draws; fold seed $s+r$ in repetition $r$; bootstrap sample $i$ seeded $s+10{,}000+i$; human-equivalent run $r$ at the $j$-th grid size seeded $s+20{,}000+1{,}000j+r$); Study~2 seed 20261031 (fold assignment; training subsets drawn from one generator seeded $20261031+\text{year}$); numerical check seed 1. Exact values in the third decimal can depend on seeds and library versions; the comparisons reported in the paper are stable across repetitions, as the reported intervals show. Study~3 takes \val{runtime-min} minutes on a laptop (Intel Core i3-1215U, 8\,GB RAM, six worker processes); everything else takes about a minute.

\end{document}